\documentclass[9pt,twocolumn,letterpaper]{article}
\usepackage[margin=0.62in]{geometry}
\usepackage{amsmath,amssymb}
\usepackage{graphicx}
\usepackage{cite}
\usepackage{jabbrv}

\makeatletter
\renewcommand\@biblabel[1]{#1.}
\newwrite\@fullrefsaux
\immediate\openout\@fullrefsaux=fullrefs.aux
\let\orig@citation\citation
\renewcommand\newcommand{\bibliographyfullrefs}[1]{%
  \immediate\write\@fullrefsaux{\string\bibstyle{opticajnl}}%
  \immediate\write\@fullrefsaux{\string\bibdata{#1}}%
  \immediate\closeout\@fullrefsaux
  \global\let\citation\orig@citation
  \clearpage
  \begingroup
  \renewcommand{\refname}{Full References}%
  \def\@bibitem##1{\item\ignorespaces}%
  \begin{thebibliography}{10}
\newcommand{\enquote}[1]{``#1''}

\bibitem{Bhandari2020Compact}
B.~Bhandari, C.-S. Im, K.-P. Lee, \emph{et~al.}, \enquote{{Compact and
  Broadband Edge Coupler Based on Multi-Stage Silicon Nitride Tapers},}
  {\protect\JournalTitle{IEEE Photonics J.}} \textbf{12}, 6602511 (2020).

\bibitem{Milton1977ModeCoupling}
A.~Milton and W.~Burns, \enquote{{Mode coupling in optical waveguide horns},}
  {\protect\JournalTitle{IEEE J. Quantum Electron.}} \textbf{13}, 828--835
  (1977).

\bibitem{Love1991Tapered}
J.~D. Love, W.~M. Henry, W.~J. Stewart, \emph{et~al.}, \enquote{{Tapered
  single-mode fibres and devices. Part 1: Adiabaticity criteria},}
  {\protect\JournalTitle{IEE Proc. J Optoelectron.}} \textbf{138}, 343--354
  (1991).

\bibitem{Fu2014Efficient}
Y.~Fu, T.~Ye, W.~Tang, and T.~Chu, \enquote{{Efficient adiabatic
  silicon-on-insulator waveguide taper},} {\protect\JournalTitle{Photon. Res.}}
  \textbf{2}, A41--A44 (2014).

\bibitem{Tseng2012Engineering}
S.-Y. Tseng and X.~Chen, \enquote{{Engineering of fast mode conversion in
  multimode waveguides},} {\protect\JournalTitle{Opt. Lett.}} \textbf{37},
  5118--5120 (2012).

\bibitem{MartinezGaraot2014Compact}
S.~Mart{\'i}nez-Garaot, S.-Y. Tseng, and J.~G. Muga, \enquote{{Compact and high
  conversion efficiency mode-sorting asymmetric Y junction using shortcuts to
  adiabaticity},} {\protect\JournalTitle{Opt. Lett.}} \textbf{39}, 2306--2309
  (2014).

\bibitem{MartinezGaraot2017Shortcuts}
S.~Mart{\'i}nez-Garaot, J.~G. Muga, and S.-Y. Tseng, \enquote{{Shortcuts to
  adiabaticity in optical waveguides using fast quasiadiabatic dynamics},}
  {\protect\JournalTitle{Opt. Express}} \textbf{25}, 159--167 (2017).

\bibitem{GueryOdelin2019Shortcuts}
D.~Gu{\'e}ry-Odelin, A.~Ruschhaupt, A.~Kiely, \emph{et~al.},
  \enquote{{Shortcuts to adiabaticity: Concepts, methods, and applications},}
  {\protect\JournalTitle{Rev. Mod. Phys.}} \textbf{91}, 045001 (2019).

\bibitem{LalauKeraly2013Adjoint}
C.~M. Lalau-Keraly, S.~Bhargava, O.~D. Miller, and E.~Yablonovitch,
  \enquote{{Adjoint shape optimization applied to electromagnetic design},}
  {\protect\JournalTitle{Opt. Express}} \textbf{21}, 21693--21701 (2013).

\bibitem{Piggott2015Inverse}
A.~Y. Piggott, J.~Lu, K.~G. Lagoudakis, \emph{et~al.}, \enquote{{Inverse design
  and demonstration of a compact and broadband on-chip wavelength
  demultiplexer},} {\protect\JournalTitle{Nat. Photonics}} \textbf{9}, 374--377
  (2015).

\bibitem{Molesky2018Inverse}
S.~Molesky, Z.~Lin, A.~Y. Piggott, \emph{et~al.}, \enquote{{Inverse design in
  nanophotonics},} {\protect\JournalTitle{Nat. Photonics}} \textbf{12},
  659--670 (2018).

\bibitem{Adjoint2025EdgeCoupler}
B.~M. Melus, J.~S. Suelzer, and R.~M. Reano, \enquote{{Experimental
  characterization and analysis of an adjoint method inverse design compact
  edge coupler solution},} {\protect\JournalTitle{Opt. Express}} \textbf{33},
  43494--43504 (2025).

\bibitem{Sun2009Adiabaticity}
X.~Sun, H.-C. Liu, and A.~Yariv, \enquote{{Adiabaticity criterion and the
  shortest adiabatic mode transformer in a coupled-waveguide system},}
  {\protect\JournalTitle{Opt. Lett.}} \textbf{34}, 280--282 (2009).

\bibitem{Horth2016Ideal}
A.~Horth, P.~Cheben, J.~H. Schmid, \emph{et~al.}, \enquote{{Ideal,
  constant-loss nanophotonic mode converter using a Lagrangian approach},}
  {\protect\JournalTitle{Opt. Express}} \textbf{24}, 6680--6688 (2016).

\bibitem{Provost1980Riemannian}
J.~P. Provost and G.~Vallee, \enquote{{Riemannian structure on manifolds of
  quantum states},} {\protect\JournalTitle{Commun. Math. Phys.}} \textbf{76},
  289--301 (1980).

\bibitem{Rezakhani2009Quantum}
A.~T. Rezakhani, W.-J. Kuo, A.~Hamma, \emph{et~al.}, \enquote{{Quantum
  Adiabatic Brachistochrone},} {\protect\JournalTitle{Phys. Rev. Lett.}}
  \textbf{103}, 080502 (2009).

\bibitem{Johnson2002Perturbation}
S.~G. Johnson, M.~Ibanescu, M.~A. Skorobogatiy, \emph{et~al.},
  \enquote{{Perturbation theory for Maxwell's equations with shifting material
  boundaries},} {\protect\JournalTitle{Phys. Rev. E}} \textbf{65}, 066611
  (2002).

\bibitem{Johnson2002Adiabatic}
S.~G. Johnson, P.~Bienstman, M.~A. Skorobogatiy, \emph{et~al.},
  \enquote{{Adiabatic theorem and continuous coupled-mode theory for efficient
  taper transitions in photonic crystals},} {\protect\JournalTitle{Phys. Rev.
  E}} \textbf{66}, 066608 (2002).

\bibitem{Zhu2025Trident}
Z.~Zhu, W.~Yue, Y.~Cai, and W.~Wang, \enquote{{Three-dimensional trident edge
  coupler with ultralow loss and broad bandwidth for standard single-mode
  fiber},} {\protect\JournalTitle{J. Opt. Soc. Am. B}} \textbf{42}, 1738--1745
  (2025).

\bibitem{Avdeev2025SiN}
S.~S. Avdeev, A.~S. Baburin, E.~V. Sergeev, \emph{et~al.},
  \enquote{{High-Efficiency Fiber Edge Coupling for Silicon Nitride Integrated
  Photonics},} {\protect\JournalTitle{Micromachines}} \textbf{16}, 1401 (2025).

\end{thebibliography}
  }%
  \endgroup
}
\makeatother
\let\oldthebibliography\thebibliography
\renewcommand\thebibliography[1]{%
  \oldthebibliography{#1}%
  \footnotesize
  \setlength{\itemsep}{1pt}%
  \setlength{\parskip}{0pt}%
  \setlength{\parsep}{0pt}%
}

\title{\textbf{Scale-Invariant Geodesic Design of Adiabatic Dielectric Waveguide Edge Couplers}}
\author{%
  \normalsize Wenfeng Wang,$^{1,2,3,*}$ Haoyang Fu,$^{1}$ Xinyu Tan,$^{1}$ Jiang Zhao,$^{1}$ Kuang Peng,$^{1}$ and Jun Zhang$^{1}$\\[4pt]
  \footnotesize\textit{$^{1}$School of Integrated Circuits, Hubei University, Wuhan 430062, China}\\
  \footnotesize\textit{$^{2}$Yangtze Laboratory, Wuhan 430205, China}\\
  \footnotesize\textit{$^{3}$GRG Metrology \& Test, Wuhan 430022, China}\\
  \footnotesize\textit{$^{*}$w.wang@hubu.edu.cn}%
}
\date{}

\begin{document}
\maketitle

\noindent\textbf{Abstract:} Compact dielectric edge couplers are usually designed with heuristic curves or numerical optimization at a fixed length. We instead define a Fubini--Study metric from the continuous transverse magnetic field, avoiding sidewall singularities of the electric field. Dividing this metric by the squared modal protection gap yields an adiabatic action whose Cauchy--Schwarz lower bound gives a closed-form, kink-free geodesic. Because its normalized shape is independent of length, one 2D mode sweep determines the optimal taper for any length, while the total arc length $S_{\mathrm{tot}}$ sets an intrinsic adiabatic length scale for comparing coupler topologies. For a $\mathrm{Si}_3\mathrm{N}_4/\mathrm{SiO}_2$ inverse taper ($400\text{ nm}$ thick, $100\text{--}1000\text{ nm}$ width at $1.55\,\mu\mathrm{m}$), we find $S_{\mathrm{tot}} = 30.36\,\mu\mathrm{m}$ and a $2.98\times$ theoretical ($2.92\times$ in vectorial eigenmode expansion) length reduction relative to a linear taper.
\medskip

Silicon nitride ($\mathrm{Si}_3\mathrm{N}_4/\mathrm{SiO}_2$) waveguides combine low propagation loss with broad spectral transparency, but their small mode area causes large coupling loss to standard single-mode fibers. Inverse taper edge couplers mitigate this mismatch through adiabatic spot size conversion. In a slowly varying taper, the total coupling loss separates into a static facet mismatch set by the tip width $w_{\mathrm{in}}$ and an axial nonadiabatic radiation loss $P_{\mathrm{rad}}[w(x)]$ accumulated along the transition. For fixed end widths $(w_{\mathrm{in}}, w_{\mathrm{out}})$, it remains challenging to derive a smooth taper $w(x)$ directly from cross-sectional modes without heuristic shapes, discrete step loss models, or reoptimization for each length.

Single-stage linear, parabolic, or exponential tapers typically require $500\text{--}900\,\mu\mathrm{m}$ in $\mathrm{Si}_3\mathrm{N}_4/\mathrm{SiO}_2$ waveguides \cite{Bhandari2020Compact}. Exploiting the rapid rise in confinement with core width, Bhandari \emph{et al.} shortened a $900\,\mu\mathrm{m}$ taper to a $76\,\mu\mathrm{m}$ four-stage piecewise linear design, achieving $0.92$ coupling efficiency to a fiber with a $4\,\mu\mathrm{m}$ mode field diameter \cite{Bhandari2020Compact}. More broadly, taper designs rely on local coupling criteria \cite{Milton1977ModeCoupling,Love1991Tapered,Fu2014Efficient}, shortcuts to adiabaticity \cite{Tseng2012Engineering,MartinezGaraot2014Compact,MartinezGaraot2017Shortcuts,GueryOdelin2019Shortcuts}, or numerical optimization at fixed lengths \cite{LalauKeraly2013Adjoint,Piggott2015Inverse,Molesky2018Inverse,Adjoint2025EdgeCoupler}. Closer to an analytical optimum, profiles independent of length were derived for two-mode coupled waveguide transformers \cite{Sun2009Adiabaticity}, and a Lagrangian constant loss taper was demonstrated in single-polarization SOI waveguides by recursively equalizing discrete Poynting overlaps \cite{Horth2016Ideal}. In particular, discrete overlap equalization omits the modal protection gap $\Delta\beta_{\mathrm{eff}}$ and breaks down at dielectric sidewalls in the continuum limit. In this Letter, we solve both problems by formulating dual-polarization taper design with the Fubini--Study metric \cite{Provost1980Riemannian,Rezakhani2009Quantum}. Built from the continuous transverse magnetic field, this metric captures mode deformation without sidewall electric field divergences \cite{Johnson2002Perturbation}. Dividing it by the squared protection gap against competing modes defines an adiabatic action. Normalizing the axial coordinate separates taper shape from length $L$, and the Cauchy--Schwarz bound yields a unique, smooth geodesic for any $L$ together with an intrinsic adiabatic length scale $S_{\mathrm{tot}}$. On a $\mathrm{Si}_3\mathrm{N}_4/\mathrm{SiO}_2$ inverse taper ($400\text{ nm}$ thick), this geodesic cuts the length by $2.98\times$ in theory and $2.92\times$ in vectorial eigenmode expansion (EME) simulations relative to a linear taper.

To formulate this variational model, consider a nonmagnetic ($\mu_r \equiv 1$), lossless waveguide of slowly varying width $w(x)$ along $+x$, transverse coordinates $\mathbf{r}_t = (y, z)$, vacuum wavenumber $k_0 = 2\pi/\lambda_0$, and time dependence $e^{-i\omega t}$. At each cross section $x$, the transverse field is expanded in the local eigenmode basis of $\varepsilon(\mathbf{r}_t; w)$:
\begin{equation}
\begin{aligned}
|\Psi(\mathbf{r}_t, x)\rangle &= a_0(x)|\psi_0(w)\rangle + \sum_{m \ge 1} a_m(x)|\psi_m(w)\rangle \\
&\quad + \int_0^{k_0 n_{\mathrm{clad}}} c(\beta, x)|\psi(\beta; w)\rangle\,\mathrm{d}\beta,
\end{aligned}
\label{eq:expansion}
\end{equation}
comprising the fundamental mode $|\psi_0(w)\rangle$, discrete higher-order modes $|\psi_m(w)\rangle$ ($m \ge 1$) of the same symmetry, and the radiation continuum $|\psi(\beta; w)\rangle$. Under the slowly varying unidirectional approximation, projecting Maxwell's equations onto Eq.~\eqref{eq:expansion} yields $\mathrm{d}c(\beta, x)/\mathrm{d}x \approx i\beta c(\beta, x) + V_{\beta 0}(x)a_0(x)$ \cite{Johnson2002Adiabatic}, where the nonadiabatic coupling matrix element $V_{\beta 0}(x) \equiv -\langle\psi(\beta; w)|\partial_w\psi_0(w)\rangle(\mathrm{d}w/\mathrm{d}x)$ (and analogously $V_{m0}(x)$ for discrete modes) drives axial radiation loss $P_{\mathrm{rad}}[w(x)]$.

To eliminate sidewall $\delta$-singularities in $\partial_w E_y$, we exploit the fact that the transverse magnetic field $\mathbf{H}_t = (H_y, H_z)$ is strictly $C^0$-continuous across arbitrary nonmagnetic dielectric interfaces, so that $\partial_w \mathbf{H}_t$ remains square integrable over the cross section. Defining the $L^2$-normalized modal state $|\psi_0(w)\rangle \equiv \mathbf{H}_{0t}(\mathbf{r}_t; w)/\|\mathbf{H}_{0t}(\mathbf{r}_t; w)\|_{L^2}$ and orthogonal complement projector $\hat{Q}(w) \equiv \hat{1} - |\psi_0(w)\rangle\langle\psi_0(w)|$, we obtain the phase-invariant Fubini--Study metric \cite{Provost1980Riemannian,Rezakhani2009Quantum}:
\begin{equation}
\begin{aligned}
g_{ww}(w) &\equiv \langle\partial_w\psi_0(w)|\hat{Q}(w)|\partial_w\psi_0(w)\rangle \\
&= \langle\partial_w\psi_0|\partial_w\psi_0\rangle - |\langle\psi_0|\partial_w\psi_0\rangle|^2 \ge 0.
\end{aligned}
\label{eq:metric}
\end{equation}
Numerically, Eq.~\eqref{eq:metric} is evaluated free of phase ambiguity via the centered magnetic field fidelity $F_H(\Delta w)$:
\begin{equation}
\begin{aligned}
g_{ww}(w) &= \frac{\big[\arccos\sqrt{F_H(\Delta w)}\big]^2}{(\Delta w)^2}, \\
F_H(\Delta w) &\equiv \big|\langle\psi_0(w-\Delta w/2)|\psi_0(w+\Delta w/2)\rangle\big|^2.
\end{aligned}
\label{eq:fidelity}
\end{equation}
Because the exact vectorial eigenmodes are orthogonal under the Poynting power inner product rather than the unweighted $L^2$ inner product of $\mathbf{H}_t$, $g_{ww}(w)(\mathrm{d}w/\mathrm{d}x)^2$ is not algebraically identical to the power weighted leakage sum $\sum_{m\ge 1}|V_{m0}|^2 + \int |V_{\beta 0}|^2\,\mathrm{d}\beta$; instead, the bounded index contrast keeps the two norms within a fixed ratio, so $g_{ww}(w)(\mathrm{d}w/\mathrm{d}x)^2$ provides a regularized upper bound proxy tracking total nonadiabatic leakage (Supplement 1, Section S1). Integrating the continuum equation by parts (with $a_0(x)$ evolving as $e^{i\int\beta_0\,\mathrm{d}x}$) yields $|c(\beta, x)| \lesssim |V_{\beta 0}(x)|/[\beta_0(w) - \beta]$, where the spectral denominator for polarization $p \in \{\mathrm{TE}, \mathrm{TM}\}$ is uniformly bounded below by the protection gap to the lowest competing mode $\beta_1^p(w)$ of the same symmetry (and cladding light line in infinite cladding):
\begin{equation}
\Delta\beta_{\mathrm{eff}}^p(w) \equiv k_0\big[n_{\mathrm{eff},0}^p(w) - n_{\mathrm{eff},1}^p(w)\big].
\label{eq:dualgap}
\end{equation}
Combining this regularized coupling scale with Eq.~\eqref{eq:dualgap}, the local radiation risk for polarization $p$ satisfies $P_{\mathrm{rad,loc}}^p(x) \lesssim \tilde{g}_{ww}^p(w)(\mathrm{d}w/\mathrm{d}x)^2 \equiv [\Theta^p(x)]^2$, defining the single-polarization adiabatic action over $x \in [0, L]$:
\begin{equation}
\begin{aligned}
\mathcal{A}^p[w] &\equiv \int_0^L \big[\Theta^p(x)\big]^2\,\mathrm{d}x = \int_0^L \tilde{g}_{ww}^p(w)\left(\frac{\mathrm{d}w}{\mathrm{d}x}\right)^2\mathrm{d}x, \\
\tilde{g}_{ww}^p(w) &\equiv \big[W_{\mathrm{ad}}^p(w)\big]^2 \equiv \frac{g_{ww}^p(w)}{\big[\Delta\beta_{\mathrm{eff}}^p(w)\big]^2},
\end{aligned}
\label{eq:action}
\end{equation}
with single-polarization adiabatic danger weight $W_{\mathrm{ad}}^p(w) \equiv \sqrt{g_{ww}^p(w)}/\Delta\beta_{\mathrm{eff}}^p(w)$ and local adiabaticity $\Theta^p(x) \equiv W_{\mathrm{ad}}^p(w)|\mathrm{d}w/\mathrm{d}x|$.

For dual-polarization operation in a symmetric waveguide cross section, $\mathrm{TE}_0$ and $\mathrm{TM}_0$ decouple, so the total adiabatic action is $\mathcal{A}[w] \equiv \mathcal{A}^{\mathrm{TE}}[w] + \mathcal{A}^{\mathrm{TM}}[w] = \int_0^L \tilde{g}_{ww}(w)(\mathrm{d}w/\mathrm{d}x)^2\,\mathrm{d}x$, with combined metric $\tilde{g}_{ww}(w) \equiv W_{\mathrm{ad}}^2(w)$, globally smooth dual-polarization weight $W_{\mathrm{ad}}(w) \equiv \sqrt{[W_{\mathrm{ad}}^{\mathrm{TE}}(w)]^2 + [W_{\mathrm{ad}}^{\mathrm{TM}}(w)]^2}$, and local adiabaticity $\Theta(x) \equiv W_{\mathrm{ad}}(w)|\mathrm{d}w/\mathrm{d}x|$. Introducing normalized coordinate $u \equiv x/L \in [0, 1]$, the total action separates exactly as
\begin{equation}
\mathcal{A}[w, L] = \frac{1}{L}\int_0^1 \tilde{g}_{ww}\big(w(u)\big)\left(\frac{\mathrm{d}w}{\mathrm{d}u}\right)^2\mathrm{d}u \equiv \frac{1}{L}\,\mathcal{J}[w],
\label{eq:decoupling}
\end{equation}
proving that the optimal normalized profile $w^*(u)$ is strictly scale invariant for all $L > 0$. Defining the endpoint invariant total geodesic arc length $S_{\mathrm{tot}} \equiv \int_{w_{\mathrm{in}}}^{w_{\mathrm{out}}} W_{\mathrm{ad}}(w)\,\mathrm{d}w$, applying the triangle and Cauchy--Schwarz inequalities yields
\begin{equation}
\begin{aligned}
S_{\mathrm{tot}}^2 &\le \left(\int_0^L W_{\mathrm{ad}}(w)\left|\frac{\mathrm{d}w}{\mathrm{d}x}\right|\mathrm{d}x\right)^2 \le L\,\mathcal{A}[w] \\
&\implies \mathcal{A}[w] \ge \frac{S_{\mathrm{tot}}^2}{L}.
\end{aligned}
\label{eq:cs}
\end{equation}
Equality holds if and only if $w(x)$ is strictly monotonic and satisfies constant adiabaticity (Euler--Lagrange geodesic):
\begin{equation}
\begin{aligned}
\Theta(x) &= W_{\mathrm{ad}}(w)\left|\frac{\mathrm{d}w}{\mathrm{d}x}\right| \equiv \Theta_0 = \frac{S_{\mathrm{tot}}}{L}, \\
\frac{\mathrm{d}^2 w}{\mathrm{d}x^2} &+ \frac{1}{W_{\mathrm{ad}}}\frac{\mathrm{d}W_{\mathrm{ad}}}{\mathrm{d}w}\left(\frac{\mathrm{d}w}{\mathrm{d}x}\right)^2 = 0.
\end{aligned}
\label{eq:geodesic}
\end{equation}
Integrating Eq.~\eqref{eq:geodesic} gives the unique closed-form implicit geodesic:
\begin{equation}
u^*(w) = \frac{1}{S_{\mathrm{tot}}}\int_{w_{\mathrm{in}}}^{w} W_{\mathrm{ad}}(\tilde{w})\,\mathrm{d}\tilde{w} \in [0, 1],
\label{eq:implicit}
\end{equation}
whose inverse $w^*(u)$ is unique, smooth, and strictly monotonic since $W_{\mathrm{ad}}(w) > 0$, globally minimizing the adiabatic action $\mathcal{A}[w]$ among all continuous 1D width trajectories between fixed endpoints $(w_{\mathrm{in}}, w_{\mathrm{out}})$ at any length $L > 0$ (Supplement 1, Section S2).

\begin{figure}[t]
\centering
\includegraphics[width=\linewidth]{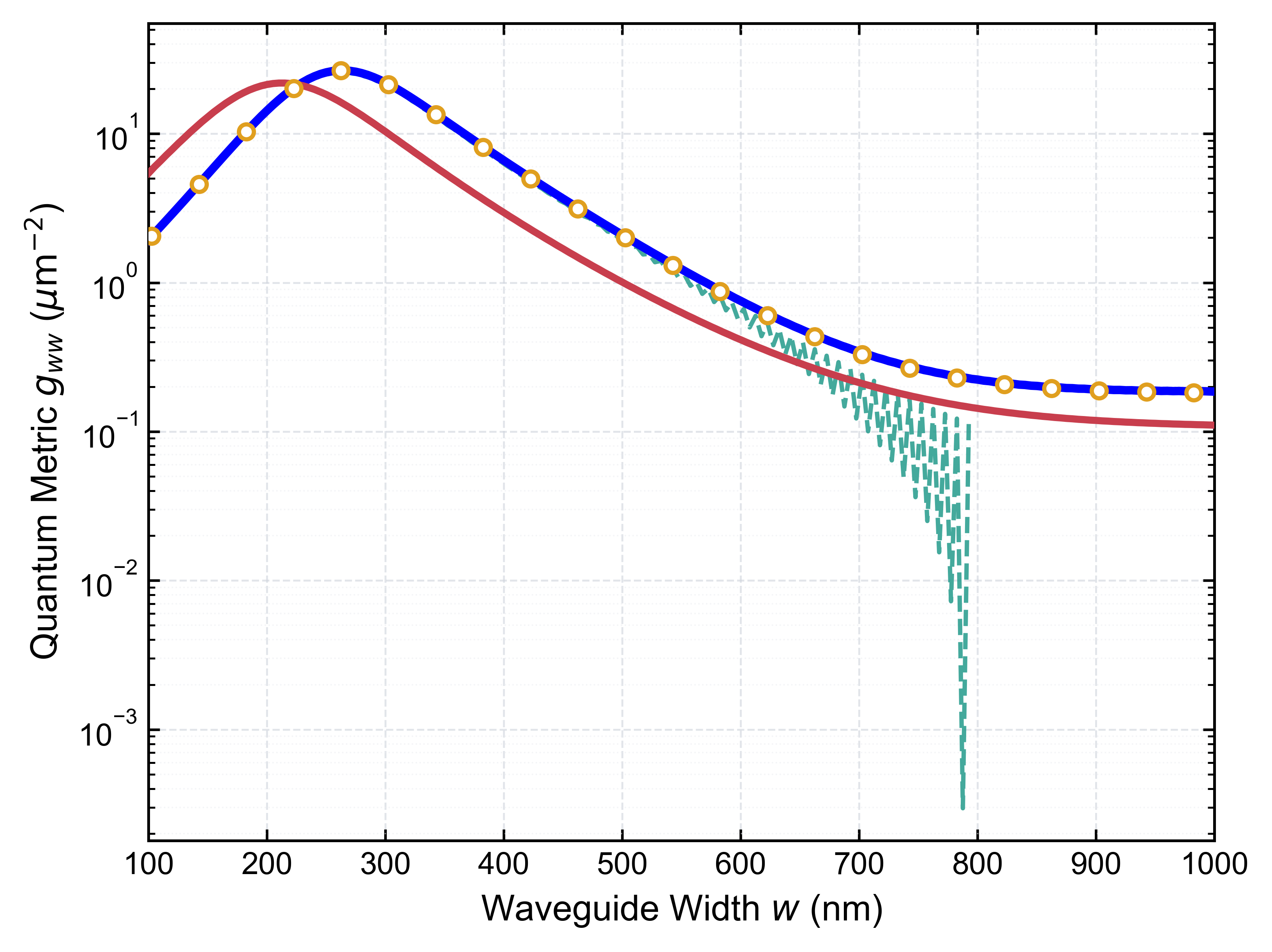}
\caption{Fubini--Study metric $g_{ww}(w)$ from $\mathbf{H}_t$ fields on a fixed grid ($\Delta w = 10\text{ nm}$) for $\mathrm{TE}_0$ (\textbf{solid blue}) and $\mathrm{TM}_0$ (\textbf{solid red}), $\mathrm{TE}_0$ step convergence at $\Delta w = 5\text{ nm}$ (\textbf{open orange circles}), and $\mathrm{TE}_0$ Poynting overlap $\mathbf{E}\times\mathbf{H}^*$ at $\Delta w = 5\text{ nm}$ (\textbf{dashed green}, failing for $w \ge 800\text{ nm}$).}
\label{fig:gww}
\end{figure}

To validate the framework, we model a $\mathrm{Si}_3\mathrm{N}_4$ ($n_{\mathrm{Si_3N_4}} = 1.979$) inverse taper ($400\text{ nm}$ thick, $w_{\mathrm{in}} = 100\text{ nm} \to w_{\mathrm{out}} = 1000\text{ nm}$) at $\lambda_0 = 1.55\,\mu\mathrm{m}$, centrally embedded in a finite $12 \times 12\,\mu\mathrm{m}^2$ $\mathrm{SiO}_2$ cladding ($n_{\mathrm{SiO_2}} = 1.444$) surrounded by air. Modes are solved with a 2D FDE solver over a $24 \times 24\,\mu\mathrm{m}^2$ PEC domain using quarter-domain symmetry. A fixed $5 \times 5\text{ nm}^2$ core mesh override across all 181 cross sections ($\Delta w = 5\text{ nm}$) keeps the mesh coordinates identical and eliminates grid drift errors. Quarter and full domain validations at $w = 200\text{ nm}$ agree to within $10^{-10}$ in $\Delta w = 10\text{ nm}$ fidelity ($F_H^{\mathrm{TE}}(10\text{ nm}) \approx 0.9986$), and halving the grid to $2.5\text{ nm}$ alters $g_{ww}$ by $0.1\%$. Choosing $w_{\mathrm{in}} = 100\text{ nm}$ provides high static modal power overlap ($0.986$ for $\mathrm{TE}_0$, $0.981$ for $\mathrm{TM}_0$) with a cleaved SMF.

Figure~\ref{fig:gww} plots $g_{ww}(w)$ from Eq.~\eqref{eq:fidelity} on a fixed grid ($\Delta w = 10\text{ nm}$). Both $\mathrm{TE}_0$ (solid blue) and $\mathrm{TM}_0$ (solid red) show a single peak as the mode transitions from cladding to core confinement. Because the $400\text{ nm}$ core height exceeds the narrow tip width, $\mathrm{TM}_0$ confines earlier, peaking at $21.9\,\mu\mathrm{m}^{-2}$ ($w = 210\text{ nm}$), whereas $\mathrm{TE}_0$ peaks at $26.6\,\mu\mathrm{m}^{-2}$ ($w = 265\text{ nm}$). By $w = 1000\text{ nm}$, both decay by over two orders of magnitude to $0.19\,\mu\mathrm{m}^{-2}$ ($\mathrm{TE}_0$) and $0.11\,\mu\mathrm{m}^{-2}$ ($\mathrm{TM}_0$). The $\Delta w = 5\text{ nm}$ $\mathrm{TE}_0$ points (open orange circles) lie directly on the $\Delta w = 10\text{ nm}$ baseline, confirming the quadratic scaling $1 - F_H^{\mathrm{TE}}(\Delta w) \propto (\Delta w)^2$. Across the weakly confined bottleneck ($w = 100\text{--}520\text{ nm}$), the $\mathrm{TE}_0$ Poynting overlap (dashed green) closely tracks the $L^2$ metric of $\mathbf{H}_t$, showing that $g_{ww}(w)$ captures physical mode coupling where adiabaticity matters most. At wider widths, where $g_{ww}$ has already dropped by over an order of magnitude, the Poynting metric deviates slightly ($520\text{--}650\text{ nm}$), oscillates strongly above $650\text{ nm}$, and fails for $w \ge 800\text{ nm}$ due to unphysical overlaps $F_{\mathrm{EH}}^{\mathrm{TE}}(5\text{ nm}) > 1$ caused by sidewall $E_y$ discontinuities. This confirms both the physical accuracy and numerical necessity of continuous $\mathbf{H}_t$ regularization (Supplement 1, Section S1).

\begin{figure}[t]
\centering
\includegraphics[width=\linewidth]{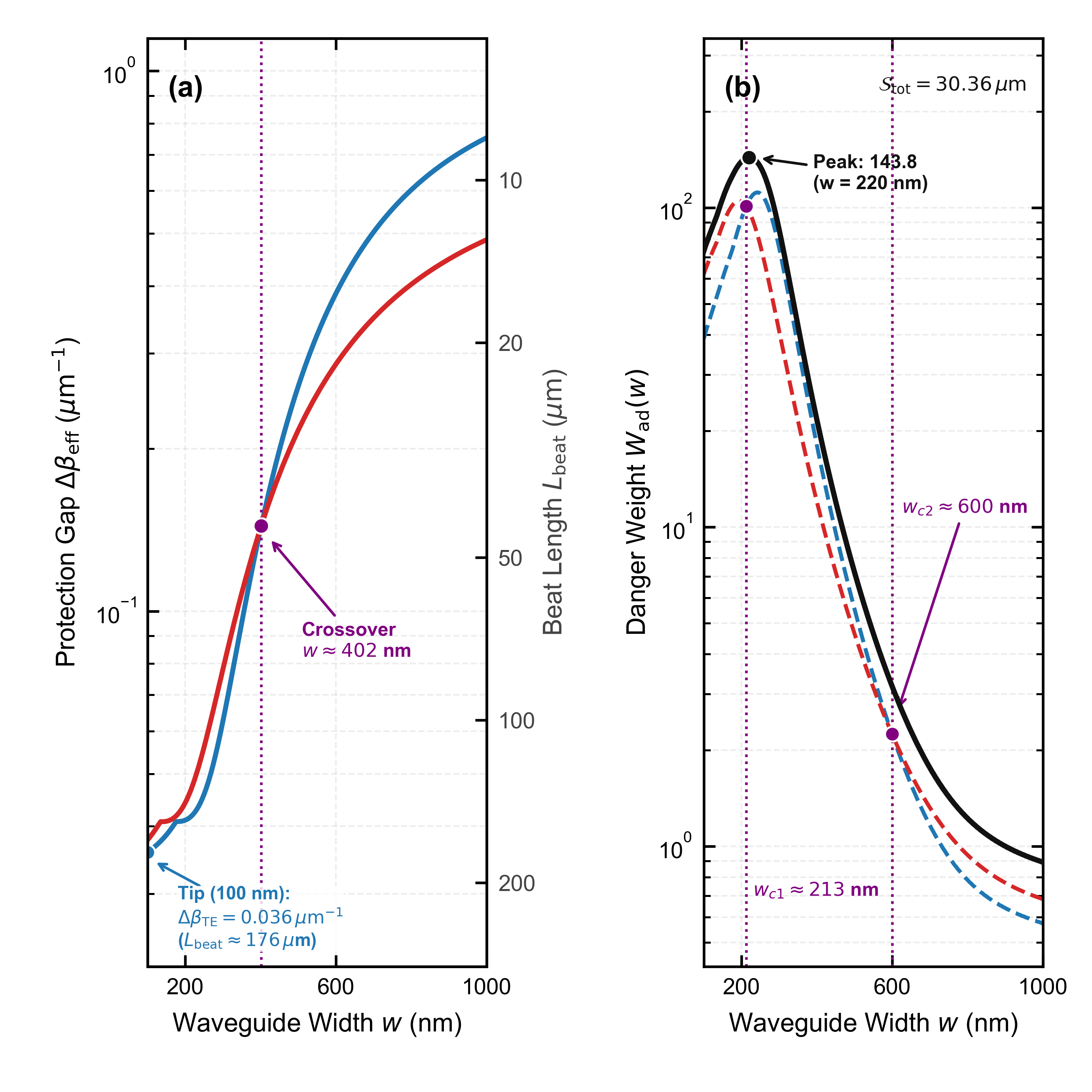}
\caption{(a) Protection gap $\Delta\beta_{\mathrm{eff}}(w)$ (left) and beat length $L_{\mathrm{beat}}$ (right) for $\mathrm{TE}_0$ (\textbf{solid blue}) and $\mathrm{TM}_0$ (\textbf{solid red}), crossing at $w \approx 402\text{ nm}$. (b) Adiabatic danger weights $W_{\mathrm{ad}}^{\mathrm{TE}}$ (\textbf{dashed blue}), $W_{\mathrm{ad}}^{\mathrm{TM}}$ (\textbf{dashed red}), and smooth dual-polarization envelope $W_{\mathrm{ad}}$ (\textbf{solid black}, $S_{\mathrm{tot}} = 30.36\,\mu\mathrm{m}$).}
\label{fig:dispersion}
\end{figure}

Figure~\ref{fig:dispersion}(a) plots the protection gap $\Delta\beta_{\mathrm{eff}}^p(w)$ and beat length $L_{\mathrm{beat}} = 2\pi/\Delta\beta_{\mathrm{eff}}$. Even below $w = 200\text{ nm}$, where the finite cladding air boundaries pull $n_{\mathrm{eff},0}$ below bulk $n_{\mathrm{SiO_2}}$, Eq.~\eqref{eq:dualgap} stays positive relative to the lowest competing cladding mode. From $w = 100$ to $1000\text{ nm}$, $\Delta\beta_{\mathrm{eff}}$ rises from a narrow tip bottleneck ($L_{\mathrm{beat}} \approx 176\,\mu\mathrm{m}$ for $\mathrm{TE}_0$) by $21\times$ for $\mathrm{TE}_0$ and $13\times$ for $\mathrm{TM}_0$.

Figure~\ref{fig:dispersion}(b) combines Figs.~\ref{fig:gww} and \ref{fig:dispersion}(a) to plot $W_{\mathrm{ad}}^p(w)$ and the smooth dual-polarization envelope $W_{\mathrm{ad}}(w)$. Across the taper, $W_{\mathrm{ad}}(w)$ spans over two orders of magnitude, falling from a peak of $143.8$ at $w = 220\text{ nm}$ to below $1$ at $1000\text{ nm}$. Between the two polarization crossovers ($w_{c1} \approx 213\text{ nm}$ and $w_{c2} \approx 600\text{ nm}$), $\mathrm{TE}_0$ leads, whereas $\mathrm{TM}_0$ leads below $w_{c1}$ and above $w_{c2}$. The quadrature envelope bridges both transitions without derivative kinks. Integrating $W_{\mathrm{ad}}(w)$ yields $S_{\mathrm{tot}} = 30.36\,\mu\mathrm{m}$, an intrinsic adiabatic length scale set solely by the cross section and end widths. It marks the adiabatic breakdown limit ($\Theta_0 \sim 1$) and sets the required length $L = S_{\mathrm{tot}}/\Theta_0$ for any target $\Theta_0 \ll 1$. For instance, $\Theta_0 = 0.1\text{--}0.3$ gives $L \approx 100\text{--}300\,\mu\mathrm{m}$, consistent with compact $\mathrm{Si}_3\mathrm{N}_4$ tapers \cite{Bhandari2020Compact}. Because $S_{\mathrm{tot}}$ depends on neither the axial shape $w(x)$ nor $L$, it serves as a direct figure of merit for comparing edge coupler topologies between the same end modes. Trident or multi-tip tapers \cite{Zhu2025Trident,Avdeev2025SiN}, for example, raise the facet effective index and spread modal reshaping across coupled cores. This widens $\Delta\beta_{\mathrm{eff}}$ and lowers $S_{\mathrm{tot}}$, directly explaining their shorter adiabatic footprints.

\begin{figure}[t]
\centering
\includegraphics[width=\linewidth]{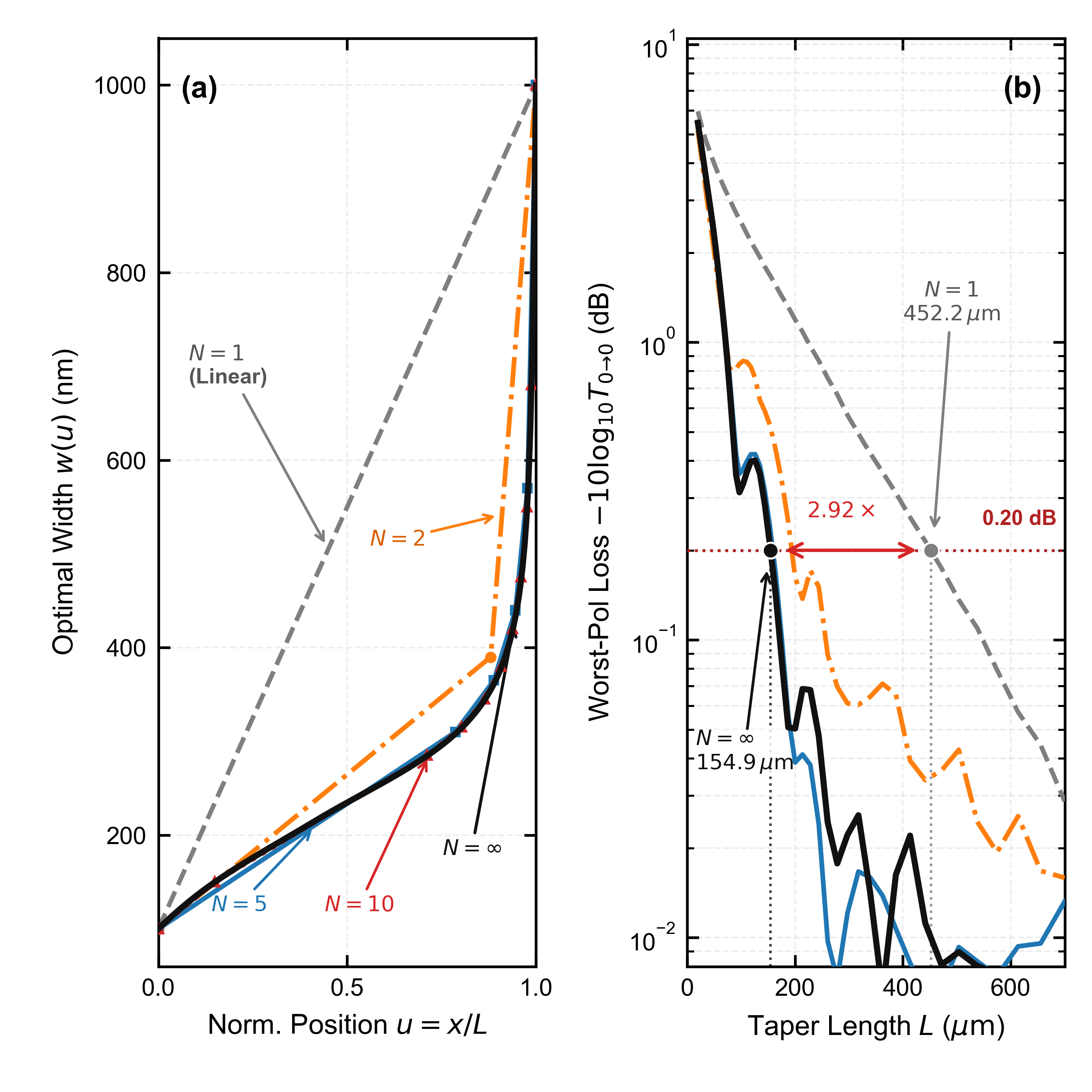}
\caption{(a) Continuous geodesic $w^*(u)$ ($N = \infty$, \textbf{solid black}) versus linear ($N = 1$, \textbf{dashed gray}) and optimal $N$-stage piecewise linear profiles for $N = 2$ (\textbf{dash-dotted orange}), $N = 5$ (\textbf{solid blue}), and $N = 10$ (\textbf{dotted red}). (b) Vectorial EME worst polarization transition loss versus length $L$ for $N = 1, 2, 5,$ and $\infty$, showing $2.92\times$ compression at $0.20\text{ dB}$.}
\label{fig:geodesic}
\end{figure}

Inverting Eq.~\eqref{eq:implicit} gives the scale-invariant geodesic $w^*(u)$ in Fig.~\ref{fig:geodesic}(a). It spends $80\%$ of the taper length ($u \le 0.8$) expanding slowly from $100$ to $313\text{ nm}$, then flares rapidly from $510$ to $1000\text{ nm}$ in the final $3\%$ ($u = 0.97\text{--}1$). For compact lengths ($L \approx 80\text{--}100\,\mu\mathrm{m}$), capping the maximum flare angle in the wide core tail preserves the slowly varying approximation and $C^1$ slope continuity while adding $\lesssim 1\%$ in length (Supplement 1, Section S3). Table~\ref{tab:segments} compares optimal $N$-segment piecewise linear approximations using the length penalty $\eta_N \equiv L_N/L_\infty$ at equal action $\mathcal{A}$ and the maximum slope jump $\max(s_{i+1}/s_i)$. A linear taper ($N = 1$) incurs $\eta_1 = 2.98$. A two-stage taper ($N = 2$) lowers $\eta_2$ to $1.23$, but its $15.5\times$ slope jump at $390\text{ nm}$ causes kink scattering. Increasing to $N = 5$ and $N = 10$ converges rapidly to the continuous geodesic ($\eta_\infty = 1$, $2.98\times$ shorter than linear) with no internal slope jump. Vectorial EME simulations in Fig.~\ref{fig:geodesic}(b) confirm these trends. At a $0.20\text{ dB}$ ($95.5\%$) worst polarization loss threshold, the geodesic needs $154.9\,\mu\mathrm{m}$ versus $452.2\,\mu\mathrm{m}$ for the linear taper. This $2.92\times$ simulated compression closely matches the $2.98\times$ prediction, while $N = 5$ closely tracks $N = \infty$ and avoids the kink excess loss seen for $N = 2$.

\begin{table}[t]
\centering
\caption{Representative Optimal $N$-Segment and Continuous Geodesic Parameters ($w: 100 \to 1000\text{ nm}$)}
\label{tab:segments}
\setlength{\tabcolsep}{4pt}
\resizebox{\linewidth}{!}{%
\begin{tabular}{ccccc}
\hline
$N$ & $\eta_N$ & $\eta_1/\eta_N$ & $\max(s_{i+1}/s_i)$ & Nodes $w_i$ ($\text{nm}$) \\
\hline
1 & 2.98 & $1\times$ & $1\times$ & $100 \to 1000$ \\
2 & 1.23 & $2.42\times$ & $15.5\times$ & $100 \to 390 \to 1000$ \\
5 & 1.04 & $2.87\times$ & $4.7\times$ & $100, 310, 365, 440, 570, 1000$ \\
10 & 1.01 & $2.95\times$ & $2.4\times$ & 10-stage optimal nodes \\
$\infty$ & 1 & $2.98\times$ & $1\times$ & Smooth geodesic $u^*(w)$ \\
\hline
\end{tabular}}
\end{table}

In conclusion, we have developed a scale-invariant geodesic method for dual-polarization adiabatic dielectric edge couplers. Using the continuous transverse magnetic field $\mathbf{H}_t$ removes moving boundary sidewall singularities from the Fubini--Study metric. Dividing this metric by $\Delta\beta_{\mathrm{eff}}^2$ yields an adiabatic action whose closed-form geodesic is smooth, kink-free, and independent of length. One 2D mode sweep thus gives the optimal taper for any length, while the total arc length $S_{\mathrm{tot}}$ benchmarks coupler topologies directly. For a $\mathrm{Si}_3\mathrm{N}_4/\mathrm{SiO}_2$ inverse taper ($400\text{ nm}$ thick, $S_{\mathrm{tot}} = 30.36\,\mu\mathrm{m}$), the geodesic reduces taper length by $2.98\times$ in theory and $2.92\times$ in vectorial EME simulations versus a linear taper. Because the formulation relies only on cross-sectional eigenmodes, it transfers directly to other integrated photonic platforms and multi-tip coupler topologies.

\medskip
{\small
\noindent\textbf{Funding.}\enspace National Natural Science Foundation of China (11174074).

\smallskip\noindent\textbf{Disclosures.}\enspace The authors declare no conflicts of interest.

\smallskip\noindent\textbf{Data availability.}\enspace Data underlying the results presented in this paper are not publicly available at this time but may be obtained from the authors upon reasonable request.

\smallskip\noindent\textbf{Supplemental document.}\enspace See Supplement 1 for supporting content.\par}

\bibliographystyle{opticajnlnt}
\bibliography{references}

\begin{thebibliography}{10}
\newcommand{\enquote}[1]{``#1''}

\bibitem{Bhandari2020Compact}
B.~Bhandari, C.-S. Im, K.-P. Lee, \emph{et~al.}, {\protect\JournalTitle{IEEE
  Photonics J.}} \textbf{12}, 6602511 (2020).

\bibitem{Milton1977ModeCoupling}
A.~Milton and W.~Burns, {\protect\JournalTitle{IEEE J. Quantum Electron.}}
  \textbf{13}, 828 (1977).

\bibitem{Love1991Tapered}
J.~D. Love, W.~M. Henry, W.~J. Stewart, \emph{et~al.},
  {\protect\JournalTitle{IEE Proc. J Optoelectron.}} \textbf{138}, 343 (1991).

\bibitem{Fu2014Efficient}
Y.~Fu, T.~Ye, W.~Tang, and T.~Chu, {\protect\JournalTitle{Photon. Res.}}
  \textbf{2}, A41 (2014).

\bibitem{Tseng2012Engineering}
S.-Y. Tseng and X.~Chen, {\protect\JournalTitle{Opt. Lett.}} \textbf{37}, 5118
  (2012).

\bibitem{MartinezGaraot2014Compact}
S.~Mart{\'i}nez-Garaot, S.-Y. Tseng, and J.~G. Muga,
  {\protect\JournalTitle{Opt. Lett.}} \textbf{39}, 2306 (2014).

\bibitem{MartinezGaraot2017Shortcuts}
S.~Mart{\'i}nez-Garaot, J.~G. Muga, and S.-Y. Tseng,
  {\protect\JournalTitle{Opt. Express}} \textbf{25}, 159 (2017).

\bibitem{GueryOdelin2019Shortcuts}
D.~Gu{\'e}ry-Odelin, A.~Ruschhaupt, A.~Kiely, \emph{et~al.},
  {\protect\JournalTitle{Rev. Mod. Phys.}} \textbf{91}, 045001 (2019).

\bibitem{LalauKeraly2013Adjoint}
C.~M. Lalau-Keraly, S.~Bhargava, O.~D. Miller, and E.~Yablonovitch,
  {\protect\JournalTitle{Opt. Express}} \textbf{21}, 21693 (2013).

\bibitem{Piggott2015Inverse}
A.~Y. Piggott, J.~Lu, K.~G. Lagoudakis, \emph{et~al.},
  {\protect\JournalTitle{Nat. Photonics}} \textbf{9}, 374 (2015).

\bibitem{Molesky2018Inverse}
S.~Molesky, Z.~Lin, A.~Y. Piggott, \emph{et~al.}, {\protect\JournalTitle{Nat.
  Photonics}} \textbf{12}, 659 (2018).

\bibitem{Adjoint2025EdgeCoupler}
B.~M. Melus, J.~S. Suelzer, and R.~M. Reano, {\protect\JournalTitle{Opt.
  Express}} \textbf{33}, 43494 (2025).

\bibitem{Sun2009Adiabaticity}
X.~Sun, H.-C. Liu, and A.~Yariv, {\protect\JournalTitle{Opt. Lett.}}
  \textbf{34}, 280 (2009).

\bibitem{Horth2016Ideal}
A.~Horth, P.~Cheben, J.~H. Schmid, \emph{et~al.}, {\protect\JournalTitle{Opt.
  Express}} \textbf{24}, 6680 (2016).

\bibitem{Provost1980Riemannian}
J.~P. Provost and G.~Vallee, {\protect\JournalTitle{Commun. Math. Phys.}}
  \textbf{76}, 289 (1980).

\bibitem{Rezakhani2009Quantum}
A.~T. Rezakhani, W.-J. Kuo, A.~Hamma, \emph{et~al.},
  {\protect\JournalTitle{Phys. Rev. Lett.}} \textbf{103}, 080502 (2009).

\bibitem{Johnson2002Perturbation}
S.~G. Johnson, M.~Ibanescu, M.~A. Skorobogatiy, \emph{et~al.},
  {\protect\JournalTitle{Phys. Rev. E}} \textbf{65}, 066611 (2002).

\bibitem{Johnson2002Adiabatic}
S.~G. Johnson, P.~Bienstman, M.~A. Skorobogatiy, \emph{et~al.},
  {\protect\JournalTitle{Phys. Rev. E}} \textbf{66}, 066608 (2002).

\bibitem{Zhu2025Trident}
Z.~Zhu, W.~Yue, Y.~Cai, and W.~Wang, {\protect\JournalTitle{J. Opt. Soc. Am.
  B}} \textbf{42}, 1738 (2025).

\bibitem{Avdeev2025SiN}
S.~S. Avdeev, A.~S. Baburin, E.~V. Sergeev, \emph{et~al.},
  {\protect\JournalTitle{Micromachines}} \textbf{16}, 1401 (2025).

\end{thebibliography}
\bibliographyfullrefs{references}

\end{document}